\documentclass[aps,prl,reprint,longbibliography,footinbib,superscriptaddress]{revtex4-2}
\usepackage{amsmath,amssymb,mathtools}
\usepackage{microtype}
\usepackage[colorlinks=true,allcolors=blue,pdftitle={Adiabatic Rigidity of Perturbed Weakly Isolated Horizons},pdfauthor={Ali Seraj}]{hyperref}
\newcommand{\eps}{\epsilon}
\newcommand{\cH}{\mathcal H}
\def\cL{{\mathcal L}}
\newcommand{\avg}[1]{\langle #1\rangle}
\newcommand{\dd}{\mathrm d}
\newcommand{\cO}{\mathcal O}

\def\bl{{\bar\ell}}
\newcommand{\bk}{\bar k}
\def\bq{{\bar q}}
\def\tlv{{\tilde v}}
\def\de{{\delta}}
\def\pd{{\partial}}
\def\bw{{\bar\omega}}
\def\bTh{{\bar\Theta}}
\newcommand{\bkap}{\bar\kappa}
\newcommand{\cd}{\nabla}
\newcommand{\bD}{\bar D}
\def\cS{{\mathcal{S}}}
\def\bcD{{\bar{\cal{D}}}}
\begin{document}
\title{Adiabatic Rigidity of Perturbed Weakly Isolated Horizons}
\author{Ali Seraj}
\email{ali\_seraj@ipm.ir}
\affiliation{School of Quantum Physics and Matter, Institute for Research in Fundamental Sciences (IPM), P.O.Box 19395-5531, Tehran, Iran}
\affiliation{Leuven Gravity Institute, KU Leuven, Celestijnenlaan 200D box 2415, 3001 Leuven, Belgium}
\begin{abstract}
We establish an adiabatic rigidity theorem for vacuum perturbations of a nonextremal weakly isolated horizon in arbitrary spacetime dimension. Assuming the perturbations admit a regular two-timescale expansion, as in an extreme mass-ratio inspiral, the horizon fields can be unambiguously split into adiabatic and oscillatory parts through an averaging operator. The Raychaudhuri and Damour equations imply that the adiabatic linear shear vanishes and that the adiabatic motion of the generators preserves both the metric and the rotation two-form. The weakly isolated structure of the horizon can therefore be extended to the averaged geometry at first perturbative order. 
\end{abstract}
\maketitle

\paragraph{Introduction.}
Stationary black holes (BHs) have certain rigidity properties. Hawking's rigidity theorem and its extensions~\cite{Hawking:1971vc,Friedrich:1998wq,Hollands:2006rj,Chrusciel:2012jk} show that the horizon  in four spacetime dimensions rotates with a single angular velocity that is constant over the horizon. Another rigidity property is the constancy of the surface gravity over the horizon, expressed by the zeroth law of BH mechanics~\cite{Bardeen:1973gs}.

While these results concern the behavior of the horizon, the classical formulation assumes stationarity of the entire spacetime. Following early studies of horizon geometry~\cite{Hajicek,Damour:1978cg,Damour:1979wya}, Ashtekar et al.~\cite{Ashtekar:1998sp,Ashtekar:2000sz} formulated a quasi-local notion of equilibrium by imposing conditions on the horizon alone. In particular, a \textit{weakly isolated horizon} can coexist with dynamical geometry away from the horizon, e.g. a pulse of gravitational radiation propagating in the exterior~\cite{Ashtekar:2001jb,Gourgoulhon:2005ng,RibesMetidieri:2024tpk}. The zeroth and first laws of BH mechanics can be recovered in this setting~\cite{Ashtekar:2000hw,Ashtekar:2001is}. Also, a quasi-local analogue of the rigidity theorem was established for nonexpanding horizons~\cite{Lewandowski:2006mx}.

The early work of Hawking and Hartle on tidal dissipation~\cite{Hawking:1972hy,Hartle:1973zz} suggested an analogy between a perturbed horizon and a viscous fluid. Damour~\cite{Damour:1979wya,Damour,Damour:1978cg,Znajek:1978nwp} made this analogy precise by showing that the projections of Einstein's equations onto the horizon, known as the Damour and Raychaudhuri equations, take the form of the Navier--Stokes and heat production equations, respectively. Further development along this line is known as the membrane paradigm~\cite{Price:1986yy,Thorne:1986iy}.

The central question of this Letter is located between total isolation and full horizon dynamics: \textit{To what extent do the rigidity properties of BHs survive in a dynamical setting?} The tidal field of a companion, for instance, can distort the horizon at linear order~\cite{Suen:1988kq,OSullivan:2015lni,Ashtekar:2021kqj}. Does this destroy the rigid properties at once? Intuitively, one may expect some rigidity properties to persist if the evolution is sufficiently adiabatic. We will show that this intuition is true in a precise sense.

An extreme mass-ratio inspiral (EMRI) is an astrophysically interesting example involving a perturbed horizon. It is among the main targets of future gravitational wave detections, especially the Laser Interferometer Space Antenna (LISA). In an EMRI, a compact body of mass $m$ rotates about a primary BH of mass $M$ with $\eps=m/M\ll 1$. 
The dynamics naturally involves two timescales: a fast orbital timescale, and a slow radiation-reaction timescale. The ratio of the two timescales is $O(\eps)$~\cite{Hinderer:2008dm}.   
Gravitational self-force theory exploits this separation of scales through a two-timescale singular perturbation~\cite{Miller:2020bft,Pound:2021qin}. The gravitational field oscillates on the orbital timescale, with amplitudes and frequencies that evolve slowly over the inspiral.

In this Letter, we introduce a coarse-graining operator on the horizon that splits two-timescale perturbations into an adiabatic part and a fast oscillatory part. Using the Raychaudhuri and Damour equations, we show that the adiabatic drift of the null rays generating the horizon is rigid, i.e., its velocity field is a Killing field of the unperturbed horizon geometry.  As a result, the weakly isolated horizon structure is preserved under adiabatic perturbations at linear order. In a companion paper~\cite{Seraj:2026iwu}, adiabatic rigidity of the horizon of a Kerr black hole is studied, and related to metric perturbations of the exterior spacetime.

\paragraph{Intrinsic horizon geometry.}
A null hypersurface $\cH$ is equipped with a degenerate metric $q_{ab}$ and a nowhere-vanishing vector field $\ell^a$, called the generator. The generator defines the vertical direction at each point on the horizon, while to be able to define horizontal directions, one defines the Ehresmann 1-form $k_a$ and the horizontal projection $q_a{}^b\equiv \de_a{}^b-k_a \ell^b$.
The triple $(\ell^a,q_{ab}, k_a)$ defines a Carrollian structure on $\cH$~\cite{Donnay:2019jiz,Ciambelli:2026xdn} satisfying
\begin{align}
	q_{ab}\ell^b=0\,,\qquad k_a \ell^a=1\,.
\end{align}
We take $\cH\simeq S^n\times\mathbb R$ to be a black-hole horizon in an $(n+2)$-dimensional spacetime. In this embedding picture, the generator $\ell^a$ is the future-directed null normal to the horizon, which is necessarily null and generates a geodesic flow on the horizon. We assume the absence of matter fields in a neighborhood of $\cH$. %
The horizontal ``inverse'' metric $q^{ab}$ is the unique symmetric tensor that satisfies $q_{ac}q^{bc}=q_a{}^b$ and $q^{ab}k_b=0$. It allows one to raise and lower indices on horizontal tensors as usual.

The deformation tensor
\begin{equation}
 \Theta_{ab}\equiv \tfrac12\cL_\ell q_{ab}
 =\sigma_{ab}+\tfrac{1}{n}\theta q_{ab},\qquad
 q^{ab}\sigma_{ab}=0
 \label{deformation}
\end{equation}
is split into the traceless \textit{shear} $\sigma_{ab}$ and the trace term proportional to the expansion $\theta$. Together, they control the evolution of the area and shape of the congruence of neighboring null generators. The deformation tensor is horizontal since
\begin{align}
	\ell^a\Theta_{ab}=\frac12 \ell^a\cL_\ell q_{ab}=\frac12 \cL_\ell (\ell^a q_{ab})=0\,.
\end{align}

We also need to define a covariant derivative $\cd_a$ on $\cH$. Requiring it to be compatible with $q_{ab}$ and torsion-free would force $\Theta_{ab}=0$, which excludes the dynamics of interest.
A suitable definition is obtained by projecting the spacetime Levi--Civita connection onto $\cH$~\cite{Damour:1979wya,Damour,Damour:1978cg}. This torsion-free derivative satisfies $\cd_\ell q_{ab}=0$ even though $\cd_a q_{bc}\neq 0$. Its action on the Carrollian structure defines the extrinsic geometry of the horizon~\cite{Ciambelli:2026xdn},
\begin{subequations}\label{connection}
\begin{align}
 \nabla_aq_{bc}&=-\Theta_{ab}k_c-\Theta_{ac}k_b\,,\label{connectionq}\\
 \nabla_a\ell^b&=\omega_a\ell^b+\Theta_a{}^b\,,\label{connectionell}\\
 \nabla_ak_b&=C_{ab}-\omega_a k_b-k_a(\pi_b+\varphi_b)\,,
 \label{connectionk}
\end{align}
\end{subequations}
in terms of the deformation tensor $\Theta_{ab}$, the rotation 1-form $\omega_a=k_b \cd_a \ell^b$, the transversal deformation tensor $C_{ab}=q_a{}^c q_b{}^d\nabla_c k_d$, and the acceleration $\varphi_a=-\cL_\ell k_a$.
The rotation 1-form can be decomposed into vertical and horizontal components as  $\omega_a=\kappa k_a+\pi_a$, where $\pi_a$ is the H\'aj\'{\i}\v{c}ek one-form, and $\kappa=\omega_a \ell^a$ is the inaffinity of the generator $\ell$.

\paragraph{The null constraints.}
In the absence of matter fields near the horizon,
\begin{equation}
 [\nabla_b,\nabla_a]\ell^b
 =R_{ba}[\nabla]\ell^b=0\,.
 \label{ricci}
\end{equation}
The first equality is the contracted Ricci identity, while the second equality comes from vacuum Einstein equations, assuming that the covariant derivative on the horizon is induced from that of the spacetime~\cite{Damour,Damour:2008ji,Chandrasekaran:2021hxc}. 
To expand~\eqref{ricci}, Eq.~\eqref{connectionell} gives $\nabla_b\ell^b=\kappa+\theta$ and
\begin{align}
 \nabla_b\nabla_a\ell^b
 &=\ell^b\nabla_b\omega_a+(\kappa+\theta)\omega_a
   +\nabla_b\Theta_a{}^b\nonumber\\
 &=(\cL_\ell+\theta)\omega_a
   +(\nabla_b-\omega_b)\Theta_a{}^b .
 \label{expandricci}
\end{align}
Thus the vacuum constraint is
\begin{equation}
 (\cL_\ell+\theta)\omega_a
 =\nabla_a(\kappa+\theta)-(\nabla_b-\omega_b)\Theta_a{}^b .
 \label{constraint}
\end{equation}
For any horizontal tensor $T$ (indices are suppressed), the horizontal derivative \(D_a T\) is defined by projecting all indices of \(\nabla_a T\) onto the horizontal subspace. In particular, \eqref{connectionq} implies that $D_a q_{bc}=0$.  Furthermore,
\begin{align}
 D_b\Theta_a{}^b
 &=q_a{}^d q_e{}^c\nabla_c\Theta_d{}^e\nonumber\\
 &=\nabla_b\Theta_a{}^b
   +k_a\Theta_c{}^b\nabla_b\ell^c
   +\Theta_a{}^b\ell^c\nabla_ck_b .
 \label{divsteps}
\end{align}
Using~\eqref{connectionell} and the contraction
$\ell^c\nabla_ck_b=-\omega_b-\varphi_b$ of~\eqref{connectionk}, we obtain an alternative form of \eqref{constraint}
\begin{align}
	(\cL_\ell+\theta)\omega_a
	=\nabla_a(\kappa+\theta)-(D_b+\varphi_b)\Theta_a{}^b+k_a\Theta_{bc}\Theta^{bc}  .
\label{constraint-alternative}
\end{align}
The vertical and horizontal projections of~\eqref{constraint-alternative} give, respectively,
\begin{subequations}
\begin{align}
 (\cL_\ell-\kappa)\theta
 &=-\tfrac1n\theta^2-\sigma_{ab}\sigma^{ab},\label{ray}\\
 (\cL_\ell+\theta)\pi_a
 &=D_a\bigl(\kappa+\!\tfrac{n-1}{n}\theta\bigr)
   \!+\!\bigl(\kappa-\!\tfrac{\theta}{n}\bigr)\varphi_a \!-\!(D_b+\varphi_b)\sigma_a{}^b .\label{momentum}
\end{align}
\end{subequations}
Equations~\eqref{ray} and~\eqref{momentum} are the null Raychaudhuri and Damour equations for a general Ehresmann connection~\cite{Ciambelli:2026xdn}, for the horizon in an $n+2$ dimensional vacuum spacetime. When $\varphi_a=0$, which is the case when horizontality is defined through a time foliation $k_a=\pd_a v$, one recovers the usual Damour equation in four-dimensional vacuum spacetime~\cite{Damour:1979wya,Damour,Gourgoulhon:2005ch}. Together, these equations express the Carrollian conservation laws on the null surface~\cite{Hopfmuller:2018fni,Donnay:2019jiz}.

We continue with the unprojected constraint~\eqref{constraint}, which requires no choice of foliation and is covariant under the rescaling $\ell^a\to\alpha\ell^a$ for $\alpha(x^a)>0$. This follows from
\begin{equation}
 [\nabla_b,\nabla_a](\alpha\ell^b)
 =\alpha[\nabla_b,\nabla_a]\ell^b=0 .
\end{equation}
Under ${\ell'}^a=\alpha\ell^a$, $k'_a=\alpha^{-1}k_a$ and $q'_{ab}=q_{ab}$, the scaling symmetry transforms horizon fields as
\begin{align}
 \omega'_a&=\omega_a+\nabla_a\ln\alpha,\qquad
 \kappa'=\alpha\kappa+\cL_\ell\alpha,\nonumber\\
 \varphi'_a&=\varphi_a-D_a\ln\alpha,\qquad
 \Theta'_{ab}=\alpha\Theta_{ab}.
 \label{rescaling}
\end{align}

\paragraph{Perturbative analysis.}
We take the background, whose fields are denoted by an overbar, to be a weakly isolated horizon (WIH)~\cite{Ashtekar:2001jb,Lewandowski:2004sh},
characterized by an equivalence class $[\bl]$ of null generators
related by positive constant rescalings, whose flow preserves
the intrinsic metric and the rotation 1-form
\begin{equation}
	\cL_\bl \bq_{ab}=0\,,\qquad
	\cL_\bl \bw_a=0\,,
	\label{background}
\end{equation}
We supplement these by the condition $\cL_{\bl}\bk=0$ on the background Ehresmann 1-form $\bk$,
which includes the special case $\bk=\dd v$ associated with a time foliation of the horizon.
Equations~\eqref{deformation} and~\eqref{constraint} then imply that $\bTh_{ab}=0$ and $\dd\bkap=0$, while $\bar\varphi_a=0$. We assume that the background is nonextremal with $\bkap>0$.

We now consider perturbations on the WIH background that preserve the Carrollian structure, but not necessarily the WIH structure.  Each field $X$ is expanded as $X=\bar X+\eps X_1+\cO(\eps^2)$.  In particular, we allow the generator $\ell^a$ to vary $\ell^a=\bl^a+\eps \ell_1^a$~\cite{Chandrasekaran:2023vzb,Ciambelli:2026xdn}. To avoid clutter, we use subscripts and parenthesized superscripts interchangeably to denote perturbative fields, i.e., \(X_1=X^{(1)}\).
Preservation of the Carrollian structure implies the following constraints
\begin{align}
	k^{(1)}_a\bl^a=-\bk_a \ell_1^a\,,\qquad q^{(1)}_{ab}\bl^b=-\bq_{ab}\ell_1^b .\label{algebraic}
\end{align}
In particular, the latter reduces the number of degrees of freedom of $q^{(1)}_{ab}$ to $n(n+1)/2$, that of an $n$-dimensional nondegenerate metric.

\paragraph{Two-timescale perturbation and averaging.}
In an EMRI the orbital and radiation-reaction timescales satisfy $T_{\rm orb}/T_{\rm rr}=\cO(\eps)$~\cite{Hinderer:2008dm}. The horizon has a response time of its own, $T_{\cal H}=1/\bkap$, set by the operator $\cL_{\bl}-\bkap$ in Raychaudhuri's equation~\eqref{ray}~\cite{Poisson:2004cw}. %

We consider perturbative fields with time dependence of the form $X_1(v,\tlv)$ where the fast time $v$ is the flow parameter of $\bl$ measured from a reference
cross section $S$. On the other hand, the slow time $\tlv$ can be most cleanly realized on the extended space $\cH\times \mathbb{R}$, where $\mathbb{R}$ is the domain of the slow time $\tlv$.
The physical space is the intersection of $\cH\times \mathbb{R}$ with the hypersurface $\tlv=\eps v$~\cite{Pound:2010pj}. Tangency to the physical space leads to 
\begin{equation}
	\frac{\dd}{\dd v}=\partial_v+\eps\partial_{\tlv}.
\end{equation}
We assume that perturbative fields are bounded in both fast and slow times. Accordingly, time derivatives of adiabatic perturbative fields appear only at second order in perturbation $\frac{\dd}{\dd v}(\eps f_1(\tlv))=O(\eps^2)$.

The separation of scales allows us to define a coarse-graining of the dynamics.
Let $\Phi_u$ be the flow of $\bl$. Its pullback $\Phi_u^*$ brings tensors along a generator to the same point for comparison.
We define the coarse-grained or adiabatic part of a tensor $X(v,\tlv)$ by
\begin{equation}
	\avg X(\tlv)=\lim_{T\to\infty}\frac1T
	\int_0^T\Phi_u^*X(\tlv)\,\dd u\,.
	\label{average}
\end{equation}
Here, the integral is over the flow of $\bl$ with $\tlv$ held fixed. The oscillatory part is accordingly defined as $X-\avg X$. %
The coarse-graining~\eqref{average} has the following useful properties
\begin{equation}
	\avg{\cL_{\bl}X}=0=\cL_{\bl}\avg X,
		\qquad \avg{\bD_a X}=\bD_a\avg X .
	\label{meanproperties}
\end{equation}
Since $\cL_\bl$ commutes with $\Phi_u^*$, the first two identities follow from boundedness and $	\frac1T\int_0^T\Phi_u^*\cL_{\bl}X\,\dd u=\frac{\Phi_T^*X-X}{T}$. 
The last identity in \eqref{meanproperties} follows from~\eqref{background} and $\cL_{\bl}\bk=0$, which imply that the flow preserves both $\bq_{ab}$ and the horizontal projector $\bq_a{}^b$, hence $\Phi_u^*(\bD_a X)=\bD_a(\Phi_u^*X)$. %
Exterior derivative likewise commutes with the averaging.

A specific realization of the two-timescale perturbation appears in gravitational self-force theory~\cite{Hinderer:2008dm,Miller:2020bft,Mathews:2025nyb} in which fields take the form of a superposition of modes
\begin{align}
	A_{\boldsymbol m}(\tlv)\,e^{i\boldsymbol m\cdot\boldsymbol\psi(v)},
	\qquad
	\frac{\dd\boldsymbol\psi}{\dd v}=\boldsymbol\Omega(\tlv) ,
	\label{modes}
\end{align}
with integer mode labels $\boldsymbol m$. 
Treating the phases and slow time as independent variables gives
$\dd/\dd v=\boldsymbol\Omega\cdot\partial_{\boldsymbol\psi}
+\eps\partial_{\tlv}$, where the slow derivative is taken
at fixed phases.
The average thus projects orthogonally onto modes with $\boldsymbol m\cdot\boldsymbol\Omega=0$~\footnote{On the Hilbert space defined by completion of finite superpositions of horizontal tensors of the form \eqref{modes}, define the mean square inner product $(X,Y)_{\rm m}=\lim_{T\to\infty}T^{-1}\int_0^T(\Phi_u^*X,\Phi_u^*Y)_S\,\dd u$, where $(\, ,\,)_S$ is the usual local inner product on $S$ with respect to the metric $\bq_{ab}$. According to von Neumann's mean ergodic theorem, the average~\eqref{average} converges in mean square norm to the orthogonal projection onto $\ker\cL_\bl$.}. 

\paragraph{Vanishing averaged deformation.}
The linearized Raychaudhuri equation implies
$(\cL_{\bl}-\bkap)\theta_1=0$.
Boundedness in fast time excludes
the exponentially growing solution, so that 
\begin{equation}
 \theta_1=0,\qquad \Theta^{(1)}_{ab}=\sigma^{(1)}_{ab} .
 \label{theta1}
\end{equation}
Since $\bTh_{ab}=0$, the linear shear is horizontal and trace-free with respect to the background. Linearizing~\eqref{deformation} and~\eqref{constraint-alternative} gives
\begin{subequations}\label{linearconstraints}
\begin{align}
 \cL_{\bl}q^{(1)}_{ab} &=2\sigma^{(1)}_{ab}-\cL_{\ell_1}\bq_{ab},\\
 \cL_{\bl}\omega^{(1)}_a
 &=-\cL_{\ell_1}\bw_a+\bar\nabla_a\kappa_1-\bar D_b\sigma^{(1)}_a{}^b .
\end{align}
\end{subequations}
For an equation of the form $\cL_\bl X_1=F$ to admit a bounded solution, $\avg F$ must vanish. 
Applying this necessary \textit{solvability} condition to~\eqref{linearconstraints} and using~\eqref{meanproperties} gives the following relations
\begin{subequations}
\begin{align}
 \cL_{\avg{\ell_1}}\bq_{ab}
 &=2\avg{\sigma^{(1)}_{ab}},\label{meanshear}\\
 \cL_{\avg{\ell_1}}\bw_a
 &=\bar\nabla_a\avg{\kappa_1}
   -\bar D_b\avg{\sigma^{(1)}_a{}^b} .
 \label{meanDamour}
\end{align}
\end{subequations}

The horizontal projection of $\avg{\ell_1^a}$ defines a \textit{velocity} field on the horizon that measures the adiabatic drift of the physical generator $\ell^a$ relative to the background $\bl^a$,
\begin{equation}
 V^a\equiv \bq_b{}^a\avg{\ell_1^b}\,, \qquad \bar k_aV^a=0 .
 \label{velocity}
\end{equation}
Since $\cL_{f\bl}\bq_{ab}=0$ for any scalar $f$, Eq.~\eqref{meanshear} gives
\begin{equation}
 \tfrac12\cL_{V}\bq_{ab}=\bar D_{(a}V_{b)}= \avg{\sigma^{(1)}_{ab}} .
 \label{strain}
\end{equation}
Tracelessness of the linearized shear then shows that the velocity field is \textit{incompressible},
\begin{equation}\label{incompressible}
 \bar D_aV^a=0 .
\end{equation}
Similarly, using $\cL_{f\bl}\bw_a=\bkap\bar\nabla_a f$ in~\eqref{meanDamour} gives
\begin{align}
 \cL_{V}\bw_a
 -\bar\nabla_a\bigl(\avg{\kappa_1}-\bkap \bk_b \avg{\ell_1^b}\bigr)
 +\bar D_b\avg{\sigma^{(1)}_a{}^b}=0 .
 \label{meandamour}
\end{align}

Contract~\eqref{meandamour} with $V^a$ and integrate over an arbitrary compact section $S$ of the horizon. The middle term integrates to zero after integration by parts and using the incompressibility condition~\eqref{incompressible}~\footnote{Let $\bar\epsilon$ be the horizontal area form
	induced by $\bq$, whose pullback to $S$ is $\dd\bar A$.
	For any scalar $f$ invariant along $\bl$, the $n$-form
	$f\bar\epsilon$ is closed since
	$\iota_{\bl}\dd(f\bar\epsilon)=\cL_{\bl}(f\bar\epsilon)=0$.
	Its integral is therefore independent of the choice of
	cross section. Moreover, for any horizontal vector field
	$X^a$ invariant along $\bl$, we have
	$(\bD_aX^a)\bar\epsilon=\cL_X\bar\epsilon
	=\dd(\iota_X\bar\epsilon)$.
	Hence, by Stokes' theorem, $\int_S (\bD_aX^a)\bar\epsilon=0$, even when $X^a$ is not tangent to $S$.}. Similarly, the first term integrates to zero since $V^a\cL_V\bw_a=V^a\bar D_a(V^b\bw_b)$. Integration by parts in the remaining term, using~\eqref{strain}, gives
\begin{align}
 0&=\int_S V^a\bar D_b\avg{\sigma^{(1)}_a{}^b}\,\dd\bar A =-\int_S\avg{\sigma^{(1)}_{ab}}\avg{\sigma^{(1)ab}}\,\dd\bar A ,
 \label{positivity}
\end{align}
where $\dd\bar A$ is the background area element. Positivity of the metric on the arbitrary compact $S$ then implies
\begin{equation}
 \avg{\sigma^{(1)}_{ab}}=0,\qquad \cL_V\bq_{ab}=0 .
 \label{shearrigidity}
\end{equation}
Furthermore, taking the exterior derivative of~\eqref{meandamour} and using~\eqref{shearrigidity} gives
\begin{equation}
	\cL_V\dd\bw=0 .
	\label{rotation}
\end{equation}
Thus the adiabatic drift $V^a$ is a linear combination
of the common symmetries of the metric $\bq$ and the
rotation two-form $\dd\bw$, with coefficients that
can depend only on the slow time $\tlv$~\footnote{The adiabatic drift $V^a$ need not be tangent to a
	cross section $S$. Its projection onto $S$ along $\bl^a$
	preserves both the induced metric and the pullback of $\dd\bw$,
	since $\cL_{f\bl}\bq=0=\cL_{f\bl}\dd\bw$ for any function $f$.
	This projection is independent of the choice of $\bk$,
	since changing $\bk$ in~\eqref{velocity} shifts $V^a$ by a
	multiple of $\bl^a$.}.

In four spacetime dimensions, the classification of WIHs in~\cite{Ashtekar:2001is} therefore determines the allowed adiabatic motion on $S$. On a spherically symmetric WIH (type I), the projection of $V^a$ onto $S$ can generate a rigid rotation about any axis. On an axisymmetric WIH (type II), it must be proportional to the axial Killing field, with a coefficient that may vary on the slow timescale. On a generic WIH (type III), $V^a$ vanishes.
In four-dimensional vacuum gravity, \eqref{shearrigidity} and \eqref{rotation} imply that $\cL_V\bar\Psi_2=0$, since $\bar{\mathcal R}=-4\operatorname{Re}\bar\Psi_2$ and $\dd\bw=2\operatorname{Im}\bar\Psi_2\,\bar\epsilon$, where $\bar{\mathcal R}$ and $\bar\epsilon$ are the Ricci scalar and area form of $S$~\cite{Ashtekar:2021wld}. 

The independence of our result from the choice of $\bk$ becomes
manifest upon reformulating the argument on the \textit{sphere of
	generators} $\cS\simeq S^n$ of the background horizon~\cite{Ashtekar:2021wld}.
Let $\Pi:\cH\to\cS$ be the quotient map identifying points on the
same integral curve of $\bl^a$. The background metric $\bq_{ab}$
and the averaged shear $\avg{\sigma^{(1)}_{ab}}$ descend to $\cS$
since they are horizontal and Lie transported along $\bl^a$.
Similarly, $\cL_\bl\avg{\ell_1}=0$ ensures that the adiabatic drift
defines a vector field on $\cS$,
\begin{equation}
	V^A\equiv(\Pi_*\avg{\ell_1})^A=e^A{}_a\avg{\ell_1^a},
\end{equation}
where $x^A$ is an arbitrary coordinate system on $\cS$, and $e^A{}_a$ denotes the differential
of the quotient map. Since $e^A{}_a\bl^a=0$, this coincides with
the pushforward of $V^a$ in~\eqref{velocity} for any choice of $\bk$.

Let $\bcD_A$ denote the Levi--Civita derivative associated with
the metric $\bq_{AB}$ on $\cS$. Equation~\eqref{meanshear} then
gives $\avg{\sigma^{(1)}_{AB}}=\bcD_{(A}V_{B)}$, whose trace
implies $\bcD_A V^A=0$.

To express~\eqref{meanDamour} on $\cS$, we first use Cartan's
identity to write
\begin{align}\label{Cartan-Damour}
	\avg{\ell_1^b}(\dd\bw)_{ba}
	&-\partial_a\bigl(\avg{\kappa_1}
	-\bw_b\avg{\ell_1^b}\bigr)
	+\bD_b\avg{\sigma^{(1)}_a{}^b}=0 .
\end{align}
While $\bw$ itself does not descend to $\cS$, its exterior
derivative does, since $\cL_\bl\bw=0$ and
$\iota_\bl\dd\bw=-\dd\bkap=0$. The scalar in parentheses
is also constant along each generator by~\eqref{meanproperties}.
Moreover, on horizontal tensors Lie transported along $\bl$,
$\bD_a$ induces a torsion-free and metric-compatible derivative on $\cS$.
By uniqueness, this derivative coincides with $\bcD_A$. Thus, Eq.~\eqref{Cartan-Damour}
reduces on $\cS$ to
\begin{align}\label{Cartan-Damour cS}
	V^B(\dd\bw)_{BA}
	&-\bcD_A\avg{\kappa_1-\bw_b\ell_1^b}
	+\bcD_B\avg{\sigma^{(1)}_A{}^B}=0 .
\end{align}
Contracting~\eqref{Cartan-Damour cS} with $V^A$ and integrating
over $\cS$ yields the analogue of~\eqref{positivity} and hence
$\avg{\sigma^{(1)}_{AB}}=0$ and $\cL_V\bq_{AB}=0$.
Taking the exterior derivative then gives $\cL_V\dd\bw=0$.
This establishes adiabatic rigidity independently of the
choice of Ehresmann connection.

The averaged rotation 1-form is likewise independent of this
choice. Indeed, for any two Lie-transported Ehresmann 1-forms
$\bk$ and $\bk'$, Eqs.~\eqref{connectionell} and~\eqref{theta1}
imply
\begin{equation}
	\avg{\omega^{\prime(1)}_a}-\avg{\omega^{(1)}_a}
	=(\bk'_b-\bk_b)\avg{\sigma^{(1)}_a{}^b}=0 .
\end{equation}
One may wonder if a perturbative coordinate transformation can remove the velocity field. A change of coordinates generated by a vector field $\xi^a$ acts as $\cL_\xi\bl=-\cL_\bl\xi$, whose adiabatic part vanishes for bounded $\xi^a$ by~\eqref{meanproperties}. 
Removing a nonzero adiabatic drift would require a first-order
gauge vector $\xi^a$ growing linearly in fast time, outside
the class of bounded perturbative gauge transformations.

Let us conclude this section by an example of adiabatic perturbations: consider a Kerr black hole with a companion on a circular equatorial orbit that is corotating with the same angular velocity as the unperturbed horizon. Helical symmetry makes the linear shear equal to its average. Equation~\eqref{shearrigidity} therefore implies that the linear shear vanishes, in agreement with the result found in~\cite{Gralla:2012dm}.

\paragraph{Extension of weak isolation.}
Using~\eqref{shearrigidity} in~\eqref{meanDamour}, one finds
$\cL_{\avg{\ell_1}}\bw_a=\bar\nabla_a\avg{\kappa_1}$.
This gradient can be compensated by a perturbative rescaling of the form~\eqref{rescaling} with
\begin{equation}
 \hat\ell=\alpha\ell,\quad \hat\omega=\omega+\dd\ln\alpha,\quad
 \alpha=1-\eps\frac{\avg{\kappa_1}}{\bkap} .
 \label{normalization}
\end{equation}
This rescaling selects the equivalence class of null normals
for the coarse-grained horizon.
For bounded $\avg{\kappa_1}$ the rescaling is positive at sufficiently small $\eps$. Since $\avg{\hat\ell_1}=\avg{\ell_1}-(\avg{\kappa_1}/\bkap)\bl$, the mean rescaled generator perturbation is a symmetry of the background WIH data,
\begin{equation}
 \cL_{\avg{\hat\ell_1}}\bq_{ab}=0,\qquad
 \cL_{\avg{\hat\ell_1}}\bw_a=0 .
 \label{symmetry}
\end{equation}
It also commutes with $\bl$ by~\eqref{meanproperties}.

The averaged data retain $\avg{q_{ab}}\avg{\hat\ell^b}=\cO(\eps^2)$ by~\eqref{algebraic}. At linear order each product in a Lie derivative contains at most one perturbed field. Thus~\eqref{meanproperties} and~\eqref{symmetry} imply
\begin{subequations}
\begin{align}
 \cL_{\avg{\hat\ell}}\avg{q_{ab}}
 &=\cO(\eps^2),\label{averagedmetric}\\
 \cL_{\avg{\hat\ell}}\avg{\hat\omega_a}
 &=\cO(\eps^2),\label{averagedWIH}\\
 \dd\avg{\hat\kappa}&=\cO(\eps^2).\label{zerothlaw}
\end{align}
\end{subequations}
Equations~\eqref{averagedmetric} and~\eqref{averagedWIH}, which can be alternatively written as $\avg{\cL_{\hat\ell}q_{ab}}=\cO(\eps^2)$ and $ \avg{\cL_{\hat\ell}\hat\omega_a}=\cO(\eps^2)$, establish adiabatic rigidity. The background WIH structure extends to the coarse-grained geometry through first order. Equation~\eqref{zerothlaw} gives the corresponding zeroth law.

\paragraph{Discussion.}

In this Letter, we have shown that Einstein's equations impose a strong constraint on the coarse-grained drift of the horizon generators under two-timescale perturbations. At linear order, this drift must generate a symmetry of the background horizon geometry. As a consequence, the WIH structure extends to the coarse-grained geometry through first order, upon a suitable rescaling of the null normal.

In~\cite{Bonetto:2021exn}, the authors raise the question of whether the averaged horizon in an inspiralling binary is a Kerr horizon with slowly evolving mass and spin.
A counterexample is provided by a Schwarzschild BH of mass
$M$ perturbed by a companion of mass $m$ on a circular orbit
of radius $r_0$. As shown in~\cite{OSullivan:2014ywd}, to
leading order in $M/r_0$, the intrinsic Ricci scalar of the
horizon acquires a quadrupolar contribution
$-2mP_2(\cos\theta)/r_0^3$. This contribution survives
coarse-graining~\eqref{average} since it is independent of
the orbital phase. The coarse-grained horizon thus acquires
a mass quadrupole linear in $m$. For Kerr, however, the
quadrupolar contribution to the Ricci scalar is
$-a^2P_2(\cos\theta)/(2M^4)+\cO(a^4/M^6)$~\cite{Gourgoulhon:2026nes},
which is quadratic in spin and hence of second order in the
perturbation around Schwarzschild. Thus, the adiabatic
deformation drives the horizon outside the Kerr family
while preserving its WIH structure at linear order, as we have shown.

Tidal deformations of black holes have recently been studied in~\cite{RibesMetidieri:2024tpk} under the assumption that the perturbed horizon remains isolated. Our results show that the adiabatic part of the tidal deformation preserves weak isolation at linear order, even in the presence of infalling gravitational radiation.

A natural question is whether our results can be extended beyond linear order.
Assuming a regular two-timescale expansion $\theta=\eps^2\theta_2+\cO(\eps^3)$, the Raychaudhuri equation~\eqref{ray} gives
$\bkap\avg{\theta_2}=\avg{\sigma^{(1)}_{ab}\sigma^{(1)ab}}$.
The resulting growth of the horizon area poses an obstruction to a straightforward extension of our first-order result to second order. Still, it might be possible to describe the coarse-grained horizon as a family of weakly isolated horizons parametrized by the slow time \(\tilde v\). We leave a careful investigation to future work.

\bibliographystyle{apsrev4-2-inspire}
\bibliography{Refs}
\end{document}